\documentclass{article}

\usepackage{arxiv}
\usepackage[T1]{fontenc}
\usepackage{xspace}
\usepackage{booktabs}
\usepackage{paralist}
\usepackage{glossaries}
\usepackage{pgfplots}
\usepgfplotslibrary{statistics}
\usepackage{colortbl}
\usepackage{tikz}
\usepackage{arydshln}
\usepackage{listings}
\definecolor{pygkw}{HTML}{008000}
\definecolor{pygstr}{HTML}{BA2121}
\definecolor{pygcom}{HTML}{3D7B7B}
\usepackage{makecell}
\usepackage[pdfencoding=auto, psdextra,hidelinks]{hyperref}

\definecolor{darkcyan}{rgb}{0.0, 0.55, 0.55}
\definecolor{darkred}{rgb}{0.64, 0.0, 0.0}
\definecolor{darkcoral}{rgb}{0.8, 0.36, 0.27}
\definecolor{darkgold}{rgb}{0.72, 0.53, 0.04}
\definecolor{applegreen}{rgb}{0.55, 0.71, 0.0}
\definecolor{ballblue}{rgb}{0.13, 0.67, 0.8}
\definecolor{burntorange}{rgb}{0.8, 0.33, 0.0}
\definecolor{charcoal}{rgb}{0.21, 0.27, 0.31}
\definecolor{brown}{rgb}{0.59, 0.29, 0.0}

\makeatletter
\def\adl@drawiv#1#2#3{%
        \hskip.5\tabcolsep
        \xleaders#3{#2.5\@tempdimb #1{1}#2.5\@tempdimb}%
                #2\z@ plus1fil minus1fil\relax
        \hskip.5\tabcolsep}
\newcommand{\cdashlinelr}[1]{%
  \noalign{\vskip\aboverulesep
           \global\let\@dashdrawstore\adl@draw
           \global\let\adl@draw\adl@drawiv}
  \cdashline{#1}
  \noalign{\global\let\adl@draw\@dashdrawstore
           \vskip\belowrulesep}}
\makeatother

\pgfplotsset{
	compat=newest,
}

\newacronym{kv}{K-V}{key-value}
\newacronym{ps}{P/S}{publish/subscribe}
\newacronym{oid}{oid}{object identifier}
\newacronym{d2d}{D2D}{device-to-device}
\newacronym{dht}{DHT}{distributed hash table}
\newacronym{soi}{SOI}{Scope of Interest}
\newacronym{pss}{PSS}{Permanent Storage Service}

\newcommand{\sys}{\textsc{Basil}\xspace}

\usepackage{pifont}
\newcommand{\xmark}{\ding{55}}%

\title{
Basil: a Key-Value Store for Federated Hyper-Local Edge  Networks
}

\date{}

\usepackage{authblk}

\newbox{\orcid}\sbox{\orcid}{\includegraphics[scale=0.06]{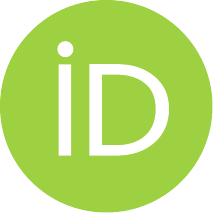}} 
\author[1,2]{Francisco Nunes}%
\author[1,2]{José Afonso}%
\author[1]{%
Hervé Paulino \href{https://orcid.org/0000-0001-7958-9740}{\usebox{\orcid}\hspace{1mm}}}
\author[1,2]{%
João A. Silva \href{https://orcid.org/0000-0002-5903-8180}{\usebox{\orcid}\hspace{1mm}}}
\author[1]{%
João M. Lourenço \href{https://orcid.org/0000-0002-8495-6442}{\usebox{\orcid}\hspace{1mm}}}

\affil[1]{NOVA LINCS, 
NOVA School of Science and Technology (NOVA FCT), NOVA University Lisbon, Portugal\thanks{This work is supported by NOVA LINCS (UID/04516/2025) with the financial support of FCT.IP:  \url{https://doi.org/10.54499/UID/04516/2025}} \linebreak
    \textbf{email}: herve.paulino@fct.unl.pt}
    
\affil[2]{At the time of his contribution to this work.}

\begin{document}

\maketitle 

\begin{abstract}

The increasing adoption of AI agents, collaborative applications, and IoT systems demands seamless integration across the device-edge-cloud continuum. However, existing storage systems neither fully exploit the storage resources available across this continuum nor provide explicit control over data placement and visibility.
This paper presents \sys, a key-value store that integrates storage across devices, edge servers, and the cloud, while allowing applications to define both data durability and scope of interest. These mechanisms determine where data is stored and disseminated, enabling applications to balance latency, resource usage, and privacy requirements.
Experimental results demonstrate the tradeoffs between regional and global data dissemination in terms of latency and resource consumption.

\end{abstract}


\glsresetall
\section{Introduction}

The exponential growth of data generated by mobile and IoT devices often overwhelms local resources, forcing applications to offload processing and storage to the cloud. However, the inherent latency and availability issues of cloud-centric models have driven the adoption of Edge Computing~\cite{ShiCZLX16}. This paradigm leverages a hierarchical structure (encompassing end-user devices, edge servers, and the cloud) to enable high-performance services through proximity.

At the edge of this hierarchy lie hyper-local networks, designed for restricted geographic areas such as smart homes or hospital campuses. A fundamental insight is that devices in close proximity often share interests in related data~\cite{SripanidkulchaiMZ03}. By facilitating direct communication, hyper-local networks enhance privacy, reduce latency, and ensure resilience against Internet outages.

Extensive research has addressed storage and computing in these environments. Some works focus on leveraging local device resources~\cite{SilvaMPL16, SongHZYYL17, ThilakarathnaPMS14, SILVA202114}, while others provide geo-distributed services supported by edge and cloud infrastructures~\cite{EdgeKV20-2, Griffin20, RedWedding18, SessionStore20, DataFog18}. Additionally, hybrid edge-cloud solutions utilize devices for caching and computation~\cite{DBLP:journals/access/MehrabiYLSRF19}. However, to our knowledge, no existing solution fully leverages the storage capabilities of the entire device-edge-cloud continuum while providing explicit control over data placement. This gap is critical for preventing the unintentional leakage of regional data to the cloud, particularly in sensitive contexts such as split and federated learning~\cite{DBLP:journals/jnca/GuptaR18, DBLP:journals/network/Liu0M021, DBLP:journals/corr/abs-2011-14818}.

An example of a hyper-local network federation with regional and global scope is
 a smart healthcare system 
deployed at a  hospital campus.
The system is
 powered by IoT wearables (patient wristbands, smart patches, room sensors) and edge servers placed at different units of the hospital.% (ICU, radiology, emergency). 
 %These devices continuously generate sensitive data like heart rate, blood oxygen levels, movement, and environmental factors.

At local scope (room/building level),  wearable devices and monitoring sensors form a hyper-local network.
These devices exchange information directly (e.g., a wearable detecting abnormal vitals instantly signals the nearby nurse’s tablet without waiting for cloud confirmation).
Data is processed on local gateways or edge servers within the ward, ensuring ultra-low latency for time-sensitive events (e.g., triggering an alarm if vitals suddenly crash).
Privacy-sensitive information never leaves the local network unless necessary.

Data of regional interest, such as aggregated ICU bed occupancy or trends in infection spread across departments, is shared and federated among edge servers within the hospital campus.
This enables  situational awareness without exposing raw patient-level data to the cloud.
Lastly, data of global interest, such as anonymized patterns useful for medical research or model updates in federated learning, is uploaded to the cloud.
%For instance, 
The machine learning models 
%for predicting early sepsis risk 
are trained locally on hospital data (split learning/federated learning), but only encrypted updates are shared globally.
The cloud aggregates global contributions from hospitals worldwide, improving models without requiring sensitive local data to leave the hyper-local or regional domains.

To enable the construction of such systems, we propose \sys, a key-value store designed for federations of hyper-local edge networks. The primary contributions of \sys are:
\begin{inparaenum}[(i)]
    \item \textbf{Integrated Continuum Storage:} A unified management of local (device), edge, and cloud storage layers.
    \item \textbf{Data Durability:} A property allowing data to be \textit{Ephemeral} (disseminated only), \textit{Temporary(d)} (available until date $d$), or \textit{Permanent}.
    \item \textbf{Scope of Interest (SoI):} A mechanism for the programmer to define data visibility and placement, categorized as \textit{Region} (local only), \textit{Regions(r)} (specific federated regions), or \textit{Global} (system-wide).
\end{inparaenum}

\begin{table*}[t]
    \centering
    \resizebox{\linewidth}{!}{
    \setlength{\tabcolsep}{1em}
    \begin{tabular}{l l l l l}
            \toprule  
        \multicolumn{2}{l}{\thead{SoI / Durability}} &  \thead{Ephemeral} & \thead{Temporary(d)} & \thead{Permanent} \\
        \midrule  
\textbf{Region}   &  \textit{Dissemination} & On the local region     &  On the local region &  On the local region  \\
\cdashlinelr{2-5}
        & \textit{Storage} & \makecell{\xmark} & Devices(d) + Edge (caching(d))  &  Devices + Edge (PSS)\\
\midrule
 \textbf{Regions(r)}   &  \textit{Dissemination} & On the local region and regions $r$ &    On the local region  and regions $r$ & On the local region and regions $r$ \\
 \cdashlinelr{2-5}
        & \textit{Storage} & Edge (transient) & Devices(d) + Edge (caching(d)) & Devices + Edge of region (PSS) + \\
&&&&        Edge of $r$ (caching) \\
% \midrule
\toprule
 \textbf{Global}   &  \textit{Dissemination} & {System-wide} &      System-wide & System-wide \\
 \cdashlinelr{2-5}
        & \textit{Storage} & Edge (transient) + Cloud (transient) & Edge (caching(d))  + Cloud(d) & Edge (caching) + Cloud \\
    \bottomrule
    \end{tabular}
    }
    \vspace{4pt}
    \caption{Relation between durability and SOI in \sys. \textit{L(transient)} means that the data is handed to level \textit{L}, in order to be disseminated to the interested nodes, but it is not stored.
    \textit{Edge(caching)} means that the data items are cached in the edge servers
    of all regions involved. \textit{Edge of region} denotes the edge server of the region that generated the data.    \textit{Edge of $r$} denotes the edge servers of regions $r$, with special value ``\textit{region}'' to denote the region that generated the data.
    \textit{L(d}) means that the data items are stored in level \textit{L} until their expiration date $d$ expires.
    }
    \label{tab:soi}
\end{table*}

The interplay between Durability and SoI is summarized in Table~\ref{tab:soi}.
%, ensures that \sys can meet the diverse privacy and persistence needs of modern distributed applications.
%
 For \textsl{Ephemeral} durability, the data is never stored; it only reaches the \gls{soi} level to be distributed to all interested parties.
For \textsl{Temporary} durability, if the \gls{soi} spans a single or multiple regions, the data is stored on the devices that support local storage until the specified expiration date, and cached on each region's edge server until the same date. If the \gls{soi} is global, the data is stored in the cloud and cached by edge servers in the regions where it was requested.
Finally, for \textsl{Permanent} durability, if the \gls{soi} is at the regional level, the target edge servers must include a \gls{pss} that ensures data persistence at the edge. At the global level, this persistence is provided by a cloud-based storage service.
 
 % What is the impact of devices mobility on the consistency of the system?
% -       Are there timestamps associated with each data item ?
% -       The management of multi keys is not clearly presented. An example of requesting (get) data associated to multiple key should help to better understand the protocol.
%1) The novelty is not clear to the reader if they have not read the third chapter.

\section{\sys}
%%%%%%%%%%%%%%%%%%%%%%%%%%%%%%%%%%%%%%%%%%%%%%%%%%%%%%
%%%%%%%%%%%%%%%%%%%%%%%%%%%%%%%%%%%%%%%%%%%%%%%%%%%%%%
%\subsection{Overview} % overall arch

%
The \sys architecture takes the form of a traditional three-tier edge storage system, with device, edge and cloud tiers.
End-user devices can use regular Wi-Fi or peer-to-peer protocols such as Bluetooth or Wi-Fi Aware to communicate with each other.
They also connect to wireless access points (APs) that have a many-to-one relationship with edge servers running on the APs themselves or on nearby computers.
%(such as cloudlets).
 Together with the devices connected to it, each edge server defines what we call a \textsl{region}.
Thus, each device belongs to a single region (although it may be within range of multiple APs). We do not impose any mobility restrictions on the devices, which can also enter and leave the system abruptly, including leaving one region and entering another.
The edge servers interact with each other to interconnect the regions within range and to communicate with the software running in the cloud and with an external \gls{pss} if \textsl{Permanent} durability is to be supported at this level.

We consider the classic crash-stop failure model, where mobile, edge, and cloud nodes can fail by crashing, but do not exhibit malicious behavior.

%\sys builds upon our previous work, \thymegb~\cite{SilvaVP20}.
%Thus, in fact, \sys's \gls{kv} interface is built upon \thymegb's time-aware reactive storage interface~\cite{SILVA202114}.
%\thymegb is a data storage and dissemination sysdevicestem for mobile devices spanning several edge network regions, such as Wi-Fi basic service sets.

%both the mobile devices and edge nodes, and share some load among them.

\subsection{The API}
\label{sec:api}
% put/get + publish/subscribe
\sys presents a typical \gls{kv} interface with some small adaptations to make it more suitable for the volatile and dynamic environments we are addressing. The motivation is to bring a loosely coupled interaction model to \gls{kv} stores that is better suited to environments composed of devices that can move around and even leave abruptly.

For starters, the API is completely asynchronous, with results received through callbacks that are installed when the operations are requested. In addition, the typical operations (\texttt{put}, \texttt{get} and \texttt{remove} data) are extended with a \texttt{subscribe} operation that provides the means to subscribe to keys, to be notified later when the data is generated.
The API also provides the \texttt{keys} operation to retrieve all available keys in the current namespace, allowing data to be browsed and queried without knowing what was previously stored. 
Finally, each data item is bound to a scope of interest and a lifetime.

%For a store with keys of type \texttt{K} and values of type \texttt{V}, 
A \texttt{put} operation receives
a collection of keys (to which the data will be bound), 
the value, 
the durability that defines the value's expiration date (\textsl{Permanent} by default),
a description that provides information about the data (such as a thumbnail for photos)
and an handler that defines the behavior to be carried out whichever the operation succeeds or fails.
A key must be bound to, at least, one scope of interest, which by default is \textsl{Global}.
An example with \textit{Region} \gls{soi} and \textsl{Permanent} persistence follows:

\begin{lstlisting}[frame=tb, basicstyle=\ttfamily\scriptsize]
var key = new Key<String>.Builder("akey").setSOI(SOI.REGION).build();
basil.put(key, value, Durability.PERMANENT, description, handler);
\end{lstlisting}

Values (or objects) in \sys are opaque sequences of bytes that are uniquely identified and can be indexed by multiple keys.
Each key can also have multiple objects associated with it.
To avoid naming conflicts, keys are organized into namespaces. These namespaces help separate data from different applications and different users/contexts within the same application. For example, in a photo-sharing application, each photo can be shared with any tags (used as keys) in the user's own namespace, thus avoiding conflicts with other users' photos. Similarly, in hyper-local games, each game can have its own namespace, allowing keys like \textit{Play} to be used freely without interference.

Each object has a unique owner, i.e. the client that stored the object in the system. Thus, a client can only delete objects that it owns~(defining an ownership relationship).
In addition, we take some inspiration from file systems: an already stored object can be (re)indexed with a new key, similar to \textsl{symbolic links}.
Especially for strings, these keys can represent paths in a \textsl{hierarchical key space}, \textit{e.g.}, \textsl{Faculty/Department/Course/Year/Exam1}. A \texttt{put} operation on such a key can be configured to index the data only on the leaf key (\textsl{Exam1}) or on all intermediate keys, making it searchable from any level in the hierarchy.

The \texttt{get} and \texttt{subscribe} operations receive a query and a handler.  The query must be an expression over keys
and may contain a pipeline of filters.
The expression over keys can include wildcards to search sub-keyspaces, \textit{e.g.} \textsl{Faculty/Department/*} will search all subkeyspaces of the given key.
The filters can specify parameters such as the time span covered by the subscription, the number of items to receive, a sorting function, and so on.   
The query may also be marked as \textit{high priority}, telling the system that matches to the query must be communicated as quickly as possible, overriding non-priority matches if necessary. 

 \begin{figure*}
 \centering
\includegraphics[width=0.8\linewidth]{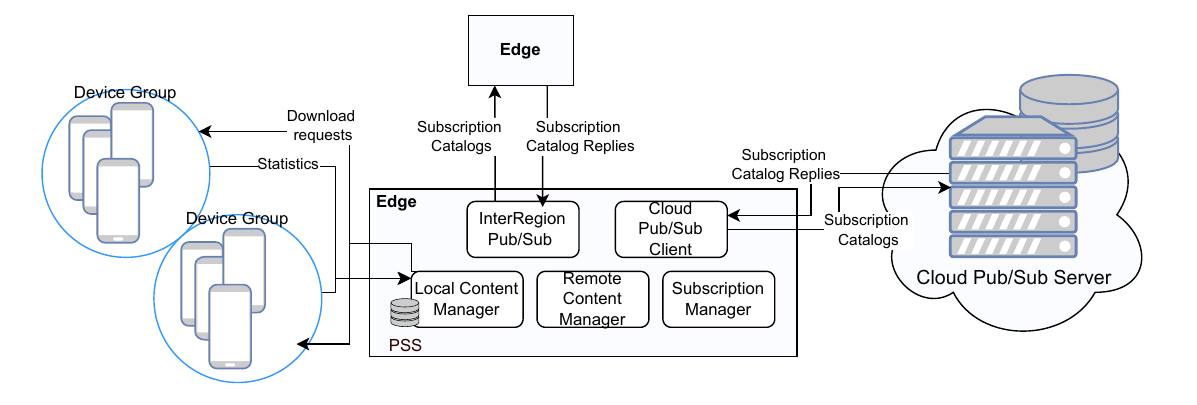}
     \caption{\sys's architecture}
     \label{fig:arch}
 \end{figure*}

Any match between a query and a publication triggers a notification. These notifications do not contain the data itself, only metadata that includes the description and a list of locations from which the data can be downloaded, if desired.

A query for a key with many published records that extend into the past can flood clients with a large number of notifications, resulting in significant communication overhead. To mitigate this effect, subscribers can specify a \textsl{notification policy} that defines how many (and which) notifications should be sent on a per-operation basis. We define three policies:
\begin{inparadesc}
\item[\textbf{All}]-- notifies the subscriber of all matching items;
\item[\textbf{Partial}]-- notifies the subscriber about a maximum of $n$ of the most recent matching items; and
\item[\textbf{Random}]-- notifies the subscriber of at most $n$ randomly selected matching items.
\end{inparadesc}
These policies only apply to past publications; subsequent matching items will be notified as usual.

The \texttt{remove} operation can remove all mappings for a key, or remove the entry for the specific key-value pair (if it exists).
The operation will only be performed for the
mappings that respect the \textsl{ownership} relationship.

\subsection{The Substrate}
\label{sec:substrate}

In this section we present the main components of \sys's  architecture, illustrated in Figure~\ref{fig:arch}, 
as well as the main interactions that occur periodically, independent of user input.

%%%%%%%%%%%%%%%%%%%%%%%%%%%%%%%%%%%%%%%%%%%%%%%%%%%%%%
\subsubsection{Devices}
\label{sec:devices}

Devices participate in the management of the region's data with  \textsl{{Region}} and \textsl{{Region}(r)} \glspl{soi}.
To support this functionality, \sys leverages
%\thyme, 
a preexistent %time-aware 
publish-subscribe system with persistence designed for mobile device networks.
% ,  proposed in \cite{SILVA202114}.
% However, 
% while that work discusses and addresses \thyme's overlay in the context of ad-hoc networks, in this work, 

The overlay operates as a cluster-based hash table tailored for infrastructure mode.
%, similar to the solution proposed in \gardenbed~(\cite{ThymeGardenBed}).
%
Accordingly, devices are organized in a group-based Distributed Hash Table (DHT), where a \textit{group} of physical nodes represents a virtual node in the overlay.
Keys are assigned to groups through hashing, and the devices within these groups are responsible for managing the subscriptions and the metadata of the objects associated with the keys.
The actual objects reside on their owner's device and, when downloaded, the device performing the operation will host a new (passive) replica, serving as a new source for future downloads. 

Building on this base behavior,  given the novel notion of durability, if an object is assigned the \textsl{Permanent} durability property, or \textsl{Temporal(d)} with \textsl{d} not yet expired, 
the group of the device at the time of the \texttt{put} operation tries to actively maintain a configurable number of replicas so that, even if there are no longer passive replicas, the object is still available in the region.
When the date \textsl{d} of a \textsl{Temporal(d)} durability expires, all actively maintained replicas and their associated metadata entries are automatically removed. Passive replicas, which were explicitly downloaded, remain in the system; however, they are no longer reachable through the standard retrieval mechanisms.

% The actual objects reside on their owner's device.
% %
% Whenever one is downloaded, the device performing the download will host a new (passive) replica of the object, serving as a source for future downloads of that object.
% %
% Furthermore, if \textsl{Permanent} durability is set for the object, the group of the device at the time of the \texttt{put} operation tries to actively maintain a configurable number of replicas so that, even if there are no longer passive replicas, the object is still available in their region.

\subsubsection{Edge}
\label{sec:subs:edge}

Each edge server associated with a specific region provides a set of services that manage and route both locally generated content and content shared from other regions.

\paragraph{Local Content Manager}
The \textit{Local Content Manager} functions as an alternative data source for devices, enabling data retrieval directly from the edge server and thereby mitigating energy consumption on end devices through offloaded data access. To achieve this, it features the Local Popularity Cache (LPC) that stores frequently accessed data associated with \textsl{Region} and \textsl{Region(r)} \glspl{soi}.

The LPC is populated through a periodic process where each device group, via its elected leader, sends statistics about the content bound to the keys it manages. Based on these statistics, the \textit{Local Content Manager} runs an algorithm to determine which objects should be downloaded from the devices to the LPC.

To support \textsl{Permanent} durability, the  service must integrate a \gls{pss}, such as an in-memory database with persistence support.
Objects with such durability property are always downloaded from the devices, independently of their statistics, and stored in the \gls{pss}, instead of the LPC.

\paragraph{Remote Content Manager} 
Manages data received from other regions through the inter-region publish/subscribe mechanism described ahead.
 Following the \textit{GardenBed} model~\cite{ThymeGardenBed}, it incorporates two distinct caches. Data that is periodically and proactively transmitted from other regions is temporarily stored in the \textit{Remote Prefetch Cache} (RPC). Given the periodic nature of these updates, the RPC is inherently volatile. To enhance data persistence and ensure availability for future access and discovery by devices within the region, entries in the RPC that have been consumed by at least one local device are promoted to the \textit{Remote Content Cache} (RCC).
 
\paragraph{Subscription Manager} 
Matches the subscriptions issued by devices within the region against the content stored in any of the edge caches. This ensures that subscribed content is promptly delivered once it becomes available through the caching services. To achieve this, it maintains a record of all subscriptions made by devices in the region, independently of the associated \gls{soi}.

\paragraph{Inter-Region~Publish/Subscribe} 
Having described the three foundational services above, we now introduce the \textit{Inter-Region~Publish/Subscribe} service, which enables data sharing with \textsl{Region(r)} \glspl{soi} across interconnected regions.
For that purpose, it periodically forwards subscriptions with such \gls{soi} (received since the previous round) to the corresponding regions $r$, for each specific \textsl{Region(r)} value. These sets of forwarded subscriptions are referred to as \textit{Subscription Catalogs}.

The replies to these catalogs are also handled periodically by the \textit{Inter-Region Pub/Sub} service, 
which leverages the content stored in the LPC (that also becomes a repository for inter-regional data exchange). 
Upon reception, the data is stored in the \textit{Remote Content Manager}'s RPC and the \textit{Subscription Manager} is contacted to match this new data against existing subscriptions, ensuring that notifications are issued to the subscribing devices

Since the data volume to be sent might exceed the available space in the requesting region's RPC, the \textit{Subscription Catalog} messages include information about the space available. This information is used to optimize the data selection process when building the reply, ensuring that the most relevant data is prioritized for transfer, within the space constraints of the region's RPC.

\paragraph{Cloud Publish/Subscribe Client}
The edge also serves as an intermediary between devices aand the software running in the cloud. 
This functionality is provided by the \textit{Cloud Publish/Subscribe Client}, which manages data associated with \textsl{Global} \glspl{soi}. Similar to the \textit{Inter-Region Publish/Subscribe} service, it constructs \textit{Subscription Catalogs}, but specifically for data of global interest, and handles the corresponding responses from the cloud. Additionally, it interacts with the \textit{Remote Content Manager} to store incoming cloud data in the RPC, and with the \textit{Subscription Manager} to match this new data against existing subscriptions.

\subsubsection{Cloud}

The cloud layer runs the \textit{Cloud Publish/Subscribe Server}   
backed up by a distributed database to store 
the objects shared with \textsl{Global} scope, the subscriptions, and the mappings performed by the devices.
Currently, we are using Cassandra\footnote{\url{https://cassandra.apache.org}}.
%~\cite{Cassandra}.

The server handles publications, which specify the data to be inserted into the database and their mappings to keys, and subscriptions, which define queries to be applied to the stored data.
At cloud level, subscriptions are bound to regions rather than individual devices. It is up to the edge servers to handle notifications within their region. 

Subscriptions come in the form of  \textit{subscription catalogs} and, similar to the edge’s \textit{Inter-Region Publish/Subscribe} service, are periodically responded to. To enhance efficiency and avoid querying the entire database for each reply, the contents of these \textit{Subscription Catalog Reply} messages are continuously built using the objects received in \texttt{put} operations from the edge servers.

For data marked with \textsl{Ephemeral} durability, the server simply adds the data to the reply messages. However, for other durability options, it also stores the data in the database, retaining it until the specified expiration date is reached.

Regarding the database, it stores mappings between keys and objects, along with metadata for each object, such as its identifier, source device and region, data size, and statistics like download counts. These statistics are crucial for ranking object popularity, which plays a key role in determining which objects should be included in a \textit{Subscription Catalog Reply} message for a given region. As at inter-region interaction, this ensures that the most relevant data is prioritized for transfer within the space constraints of the target region's RPC.
For this purpose, it is also important to track which objects are already stored in each region, to avoid redundant transmissions.

%
% To optimize subscription responses, objects are indexed both by identifier as by keys for efficient retrieval.

Lastly, the mappings-related information includes ownership information to ensure the semantics of the \texttt{remove} operation.

% The \textit{subscription catalog send period} must be configured at deployment time for each edge server, via a configuration file. Similarly, the \textit{subscription catalog reply period} must be defined for all servers: edge and cloud.

\subsection{The Operations}

In this section, we describe the system's actions triggered by user interaction.

\subsubsection{SUBSCRIBE}
\label{sec:subscribe}
% All subscriptions issued within a region are sent to the edge server, which, depending on the \gls{soi},
% follows different execution flows to match the subscription against the relevant data. Additionally, based on the query's time span the  server's \textsl{Subscription Manager} also stores the subscription  to be able to notify the device of future content.
%
%
% For operations with \textsl{Region} or \textsl{Region(r)} \gls{soi},
% the server's \textsl{Subscription Manager} matches the subscription against content in the LPC and the \gls{pss} to obtain content published in the region.
% %
% For operations with \textsl{Region(r)}  or \textsl{Global} \gls{soi}, respectively, the \textsl{Inter-Region} and \textsl{Cloud Pub/Sub} services  add the subscription to the current subscription catalogs for the target regions or the cloud.
% %
% High-priority queries bypass this periodic process and are sent, and responded, immediately.

All subscriptions within a region are sent to the edge server, where, based on their \gls{soi},  follow distinct execution flows to match relevant data currently available in the caches and to contribute to the next iteration of the \textit{Subscription Catalog}.
Additionally, they are stored in the server's \textsl{Subscription Manager}, enabling notifications to devices about future content that matches the query's time span.

For \textsl{Region} or \textsl{Region(r)} \gls{soi} operations, the \textsl{Subscription Manager} matches subscriptions against content in the LPC and the \gls{pss} to retrieve region-specific content. For \textsl{Region(r)} or \textsl{Global} \gls{soi} operations, the \textsl{Inter-Region} and \textsl{Cloud Pub/Sub} services add the subscription to the catalogs for the target regions or the cloud. High-priority queries bypass this process and are addressed immediately.

% Also periodically, both the cloud and regions respond to these catalogs with the objects from their storage (database or LPC, respectively) relevant to the queries. The \textit{subscription catalog send period} must be configured at deployment time for each edge server, via a configuration file. Similarly, the \textit{subscription catalog reply period} must be defined for all servers: edge and cloud.
% %
% High-priority queries bypass this periodic process and are responded immediately. 

% When new objects arrive in a region, they are placed in the RPC. Subsequently, the \textit{Subscription Manager} matches them with region's subscriptions, notifying all interested devices. If an object is downloaded by any device, it is moved from the RPC to the RCC, ensuring longer-term availability.

\begin{figure}[t]
    \centering
\includegraphics[width=1.05\linewidth]{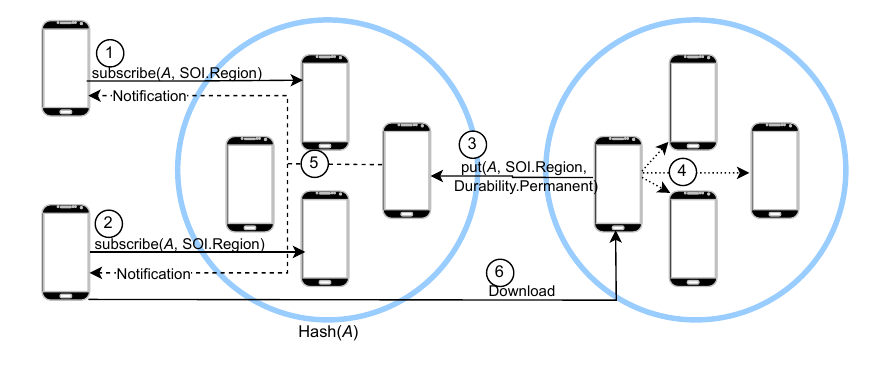}
    \caption{Key matching process for data with \textsl{Region} \gls{soi}. In  steps (1 and 2), two devices subscribe to key \textit{A} with a \textsl{Region} \gls{soi}. This  request is sent to a device within the group managing that key, which then replicates the subscription information across the group (not illustrated). In step 3, a different device uploads an object to the same key. Since the operation specifies \textsl{Permanent} durability, the object is replicated within the device's group (step 4). Upon matching the new object with the existing subscriptions, the group sends out the corresponding notifications (step 5). Subsequently, one of the subscribed devices opts to download the object (step 6), while the other does not.}
    \label{fig:regional_match}
\end{figure}

% Subscriptions with \textsl{Region} or \textsl{Region(r)} \gls{soi}
%  are also sent to the device groups in the
%  DHT-based publish-subscribe service responsible for each subscribed key. These groups determined by hashing each key, as illustrated in steps 1 and 2 of Figure~\ref{fig:regional_match},
%  match the subscription against the stored data and issue the necessary notifications (step 5).  Depending on the query's time span, they also store the subscription to notify the device of any future content.

Subscriptions with \textsl{Region} or \textsl{Region(r)} \gls{soi} are sent to device groups in the DHT-based publish-subscribe service for each subscribed key. These groups, determined by hashing each key, match subscriptions against stored data and issue necessary notifications (step 5). Depending on the query's time span, they also store subscriptions to notify devices of future content.

\subsubsection{GET}
The \texttt{get} operation can be seen as a special case of \textit{subscribe}
that only targets content that is available at the time of the operation.
Accordingly, it behaves similarly to a subscription, but at the edge, it is stored only temporarily by the \textit{Subscription Manager} until the relevant data to fulfill the query can be retrieved.
Given that, in the context of regional \glspl{soi}, all necessary data is readily accessible in the LPC or the \gls{pss}, the subscription is immediately discarded. For other \gls{soi}, the subscription is matched against data in both the RPC and the RCC, and stored until the reply to the next subscription catalog is received.
%\todo[inline]{tal como está nao retorna tudo. rever}

For \emph{Region} or \emph{Region(r)} \glspl{soi}, the query 
is also processed but not stored by the DHT-based publish-subscribe service.

\subsubsection{PUT}
\label{sec:ops:put}
If the object has \textsl{Global} \gls{soi}, 
the object itself and its metadata are sent to the edge server managing the region.  Upon arrival, this info is stored in the LPC,  and all users in the region who subscribed the key are notified. 
%Subsequently, 
% the server sends the data and metadata to the cloud infrastructure, where they are handled by the Cloud Publish/Subscribe
% Server.
%

In the case of  \emph{Region} or \emph{Region(r)} \glspl{soi}
the metadata of the  object is sent
 to all device groups responsible for managing the metadata associated with the keys to bind to the object. Each of these groups will issue notifications to all devices with active subscriptions on the key managed. 
 The object itself is stored on the device issuing the operation. 
Figure~\ref{fig:regional_match} illustrates the process of matching between \texttt{put} and \texttt{get}/\texttt{subscribe} operations.
Both devices that subscribed to the key are notified of the new data, but only the former (after inspecting the received description) effectively performs the downloads.
Given that durability was set to \textsl{Permanent}, the object is actively replicated within the owner's group.

Recall from Section~\ref{sec:subs:edge}, the region's \textit{Local Content Manager} periodically
populates its LPC with content downloaded from the region's devices, 
which serves as the repository to reply to other regions’ subscription catalogs.

\paragraph{Remapping Objects}
The \texttt{put} operations enables the programmer to associate a given object with multiple keys simultaneously, by passing a collection of keys as an argument, rather than a single key. This functionality allows for flexible and efficient mapping of the object to multiple identifiers in one operation.

Moreover, later remapping operations are also allowed.
Whenever the object to be published already exists in the system, the \texttt{put} operation only registers a new mapping from the given keys to such object.
For efficiency reasons, the system does not search the entire storage substrate to check if each published object already exists. The verification is limited to information local to the publishing device, meaning the object involved in the procedure must already be stored locally on the device. 
For instance, given a \sys instance of type \lstinline[basicstyle=\ttfamily\footnotesize]{Basil<String, Serializable>}, 
the following code will remap the received data items (bound to key $A$) to $B$, causing them to be accessible from both keys.
\begin{lstlisting}[frame=tb, basicstyle=\ttfamily\footnotesize]
basil.get("A", new DownloadHandler<Serializable>() {
  void onSuccess(Serializable value, Metadata md) {
    basil.put("B", value, md.getDescription(), handlerForPut);
  }
  void onFailure(String reason) { ... }
});
\end{lstlisting}

The \lstinline{DownloadHandler}
class provides access to the value received and its metadata. If the metadata is not relevant (\textit{e.g.} the subsequent \lstinline[basicstyle=\ttfamily\footnotesize]{put} would not include the item's description) a simpler type of handler could be used.

\medskip
In the presence of a remapping, the client requests a \texttt{link} operation instead of a \texttt{put},  to 
associate the new keys to the object.
Once again, we distinguish between \textsl{Global} and 
\textsl{Regional} \glspl{soi}.

In the former case, the device sends a \textsl{Link} message to the edge server, which forwards it to the cloud, where the object's metadata in the database is updated, and a new mapping between the keys supplied in the operation and the object is also created. Next, the cloud notifies the edge servers that have interested in the new keys with  so that the object that underwent the \texttt{link} operation  may be updated, if it is part of the edge servers' cache.

\begin{figure}[tb]
    \centering
    \includegraphics[width=\columnwidth]{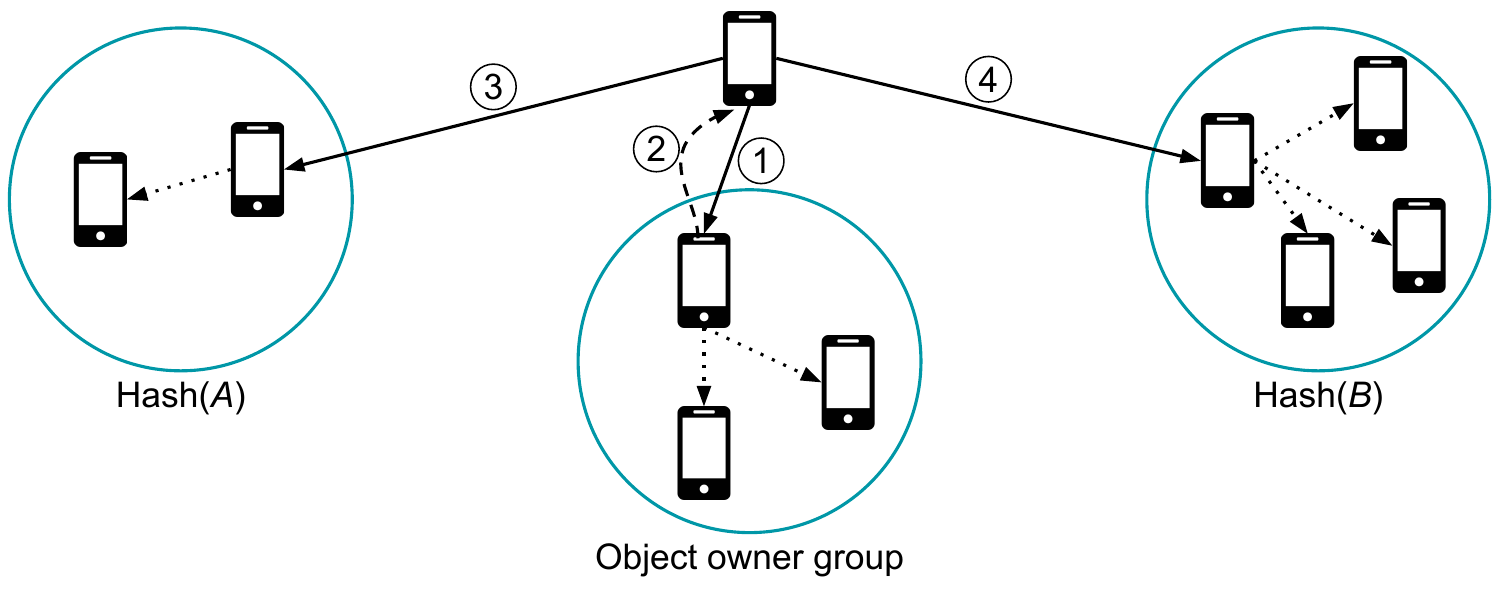}
    \caption{Linking a value indexed by key $A$ to a new key $B$ with \textsl{Region} \gls{soi}.
    First, in step 1, the linker node sends a message to the value's owner group with the new key to be indexed by.
The nodes in the group keep track of that new key and return all the keys previously bound to  the value~(in step 2).
Then, is the linker's responsibility to:
a) update the object's metadata in the groups responsible for the previously bound keys~(in step 3); and
b)  index the updated metadata in the group responsible for the new key, via a \textit{Put} message~(in step 4).
These last two steps~(i.e., 3 and 4) can be executed in parallel.
}
    \label{fig:link}
\end{figure}

In the \textsl{Region} \gls{soi}  context, we define the group to which the original publisher belonged at the time of the original publication as the \textit{object's owner group}, i.e. the group responsible for keeping track of the value's keys.
Hence, whenever a new key is bound to an object, the owner group has to be contacted to update its state.
Additionally, a \textit{Put} message is sent to the group managing the new key (\lstinline{"B"}, in the example above) to store the object's metadata, which is used to match the object against existing and future subscriptions associated with the new key.
For consistency's sake, we also enable an optional update of the metadata on groups managing keys previously bound to the object (\textit{e.g.}, \lstinline{"A"}, in the example above). This step guarantees that all subsequent subscription matches for these keys reflect the new mapping information.
Figure~\ref{fig:link} illustrates the workflow of the \texttt{link} operation for the \textsl{Region} \gls{soi}, including the optional metadata update.

Reckoning that in many use cases, object's will only be mapped by the keys passed in the initial \texttt{put} operation, we define such behavior to be the one by default, 
and provide the means for the programmer to explicitly set up the \textit{remap} functionality by using a more comprehensive version of the \texttt{put} method as follows:
\begin{lstlisting}[frame=tb, basicstyle=\ttfamily\footnotesize]
var pub = new Publication.Builder(value, "A").enableRemap().build();
basil.put(pub, handler);
\end{lstlisting}

The  behavior by default will result only in step 3 of Figure~\ref{fig:link} for the single \texttt{put} operation for the object, bypassing steps 1 and 2, necessary to set up the  state for managing remaps, and discarding the optional step 4.

\medskip
In what concerns \textsl{Region(r)} \gls{soi},
if the object being remapped is to reach other regions, the edge servers in $r$ that have interest in the new keys are, once again, notified to update the target objects still in their caches.

\subsubsection{DOWNLOAD} 
In the sequence of a \texttt{subscribe} operation,
whenever a notification is received, users can opt
for handler types that cause the object to be automatically downloaded or
for handler types that allows them to decide whether or not to download the object.
This decision  can be made by inspecting the object's metadata, namely the description included (if any).

An object may be replicated across several nodes due to previous downloads or active replication. To determine which replica to download from, we use an existing replica selection algorithm. 
%the Wasabi algorithm proposed in~\cite{DBLP:conf/mobiquitous/DiasSP21}.
This algorithm leverages the set of locations, included in the object's metadata, where the object is available for download.

If the edge is identified as the selected source (meaning the received metadata indicates that the object is cached at the edge, and the edge was selected as the best replica among the ones available), the request is sent to the edge server. The server checks if the requested data is indeed present in its cache. If found, the data is promptly transmitted to the device. If not, the request is forwarded either to the cloud server or to the region of origin, depending on the \gls{soi}. Upon receiving a reply, the object is cached at the edge and then sent to the requesting device.
On the other hand, if a neighboring device is selected as the source, the request is directed to that device.

\subsubsection{REMOVE}

The \texttt{remove} operation deletes the mappings created by the \texttt{put} operation, respecting the ownership relationship at the target storage level(s).
% The \texttt{remove} operation is the opposite of the \texttt{put} operation. It functions in the same contexts as the latter to delete the mappings that respect the ownership relationship at the target storage level(s).

In particular, for the \textsl{Region} \gls{soi}, the operation is sent to the target group and the edge server (to update its cache). For \textsl{Regions(r)}, the operation is also forwarded to the reachable regions, so that the respective edge servers can also update their caches. For the \textsl{Global} \gls{soi}, the operation is forwarded by the local edge server (which also updates its cache) to the cloud, and from the cloud to regions that have the mappings to be removed, as the cloud knows which regions have replicas of each object.

Both at region and cloud levels, to prevent \textsl{ghost} objects---objects without keys and therefore unreachable---the cloud server and/or the overlay group responsible for each key keeps track of  \textsl{object key counters}. When the counter for a specific object reaches zero, the object is removed from the system, functioning like a garbage collection mechanism.

The opposite \texttt{unlink} operation is very similar, but with the purpose of removing already associated keys.
It, however, can only be issued by the object's owner, or if the key to be unlinked was linked by the issuing client in the first place.

\subsubsection{KEYS} 

In our target volatile environments, devices can come and go freely, making it challenging for them to stay aware of what data is being generated and stored in the system. To fully utilize the \gls{kv} data model, we created a \texttt{keys} operation that lists all existing keys in a given namespace.
Naturally, for namespaces with many keys, this operation should be used with care.

To support the operation, we reserved a special key $K$, where we publish the keys being used. 
The \texttt{keys} operation subscribes to $K$ with an infinite time span. The registered handler then tracks the received keys, maintaining a local key set. 
When available, this key set is used to prevent duplicate keys by checking the local set before publishing a new key.

Whenever a \texttt{put} operation is issued, the client's local key set is queried for the inserted key to determine if a new key needs to be published as part of the operation. These publications place the necessary information only in the description field in the metadata, avoiding the need to download a data item when a notification is received, as it already contains the metadata with the description.

At the edge, we elevate the reserved key to the highest popularity level, ensuring it is always treated as popular by the edge nodes and propagated across network regions. This ensures a globally consistent and eventual set of keys across the system.

The set of keys can be queried from any point in the hierarchy. Therefore, the \texttt{keys} operation without a parameter returns all the keys in the system. On the other hand, providing a path as a parameter returns all the keys available beneath that path, akin to listing a directory in a file system.

\subsection{Handling Mobility}
Mobility within a region requires no special handling, as device group composition is not based on location.

Whenever a device leaves a region, its absence is detected by other members of its device group, through a heartbeat mechanism, and the edge server is notified. The edge server then iterates over the device’s subscriptions to update the region’s subscription catalog and to
issue an \texttt{unsubscribe} message for all tags with a regional \gls{soi} that the device had subscribed to.
These messages are grouped by device group and dispatched to each corresponding group.

Regarding the content put in the system by the disappearing device, 
 if the \gls{soi} is regional---meaning the object is managed within the region---and the durability is set to \textsl{Permanent} or \textsl{Temporal(d)}, with \textsl{d} not yet expired, the system ensures that a minimum number of replicas is maintained (see Section~\ref{sec:devices}).
This mechanism ensures that data remains accessible even if the originating device is lost, effectively preserving the intended durability in the face of transient departures and temporary failures.

When a device enters (or renters) a  region, its active subscriptions are reinstalled (issued and processed as described in Section~\ref{sec:subscribe}), enabling the device to receive any new matching content.

 \section{Experimental Results}
%%%%%%%%%%%%%%%%%%%%%%%%%%%%%%%%%%%%%%%%%%%%%%%%%%%%%%
%%%%%%%%%%%%%%%%%%%%%%%%%%%%%%%%%%%%%%%%%%%%%%%%%%%%%%

The experiments conducted aimed to measure the impact of using local (device) storage instead of edge or cloud storage when supporting the different 
 \glspl{soi}. 
The experiments varied parameters to assess performance using metrics such as milliseconds for latency, bytes for network data usage, and percent hours for device power consumption. 
%These evaluations aimed to provide insights into optimizing system performance under different scopes.

\subsection{Testing Infrastructure}

% \begin{table}[t]
% \centering
% \resizebox{\columnwidth}{!}{
% \begin{tabular}{lcc}
% \hline
% Device           & HUAWEI MediaPad T5     & Samsung S10+  \\ \hline
% CPU                   & 
% \begin{tabular}[c]{@{}c@{}} Hisilicon Kirin 659  \\
% 4 x 2,36GHz \& 4 x 1,7GHz  
% \end{tabular}   &
% \begin{tabular}[c]{@{}c@{}} Qualcomm SDM855 Snapdragon 855 \\
% 1 x 2,84 GHz Kryo 485 \& \\
% 3 x 2,41 GHz Kryo 485 \& \\
% 4 x 1,78 GHz Kryo 485
% \end{tabular}    \\
% RAM                   & 3 GB        & 8 GB             \\
% Storage    
% & 32 GB        & 128 GB            \\
% Batery               & 5.100 mAh      & 4.100 mAh           \\
% Wi-Fi                 & WiFi (802.11 a/b/g/n/ac) & WiFi (802.11 a/b/g/n/ac) \\
% OS                    & Android 8.0 + EMUI 8.0   & Android 12.0 + One UI 4.1\\
% \hline\vspace{.2ex}
% \end{tabular}
% }
% \caption{Specifications of the mobile devices.}
% \label{tab:especificações-tablet}
% \end{table}

To evaluate the various metrics, we conducted experiments with both real and emulated devices.
The real devices included a HUAWEI MediaPad T5
tablet running Android 8
and several Samsung S10+ smartphones running Android 12, communicating with each other and the edge server via WiFi.

For device emulation, we leveraged an existing trace-based framework used in several previous works~\cite{DBLP:conf/europar/SanchesSTP20,DBLP:conf/mobiquitous/DiasSP21,ThymeGardenBed,DBLP:journals/fgcs/BarretoPSP23,DBLP:conf/nca/SaramagoSPL25,DBLP:conf/sac/PachecoVP25}.
This framework emulates
the mobile devices that run
 \sys code on separate threads within a single Java virtual machine. However, all inter-device communication is simulated using an internal message-passing system.
The region is divided into groups based on a given number of devices, with each group performing operations independently.

User interaction with the devices is defined by traces, which are lists of operations of type
$\langle t, n, op, v_1, \dots, v_n\rangle$,
where $t$ is the simulation time instant when the operation must be executed and $n$ is the identifier of the node performing the operation $op(v1, \dots, v_n)$.
The operations include those in the \sys interface, plus others for device management, such as specifying when a nodes joins or leaves the network.

In both  environments, the mobile devices (or the computer running the emulated devices) are connected to the wired network via WiFi.
They interact with the edge server in their region, which in turn communicates with the cloud. We deployed the edge servers on  personal computers,
each of them placed on a separate network.

 For the cloud environment,  we deployed an Ubuntu virtual machine on the France Central Microsoft Azure  data center. This VM was configured with 2 vCPUs, $8\, \mathrm{GB}$ of RAM and $16\,\mathrm{GB}$ of temporary storage. Its role was to run the \textit{Cloud Pub/Sub Server} and the Cassandra database.

\subsection{Methodology}
Two different methods were used in the experiments conducted. For Method 1, we developed a parameterized benchmark framework 
capable of performing \texttt{put} and \texttt{get}/\texttt{subscribe} operations on a predefined set of keys. Each experiment can be configured with the following parameters:
\begin{inparaenum}
    \item Number of operations to perform on each device;
\item Size of the objects in bytes;
\item $\%$ of \texttt{put} vs. \texttt{subscribe} operations;
\item $\%$ of operations with regional versus \textsl{global} \gls{soi};
\item $\%$ of prioritized subscriptions; and
\item $\%$ of publications that add a new key to an existing object.
\end{inparaenum}
For real devices, we integrated this framework into a dedicated Android application, while for emulated devices, we integrated it into the trace-based framework, adding an additional parameter to specify the number of devices running the experiment.

Method 2, available only for emulated devices, uses custom traces to
simulate specific scenarios. Unlike Method 1, which executes operations
randomly within user-defined constraints, Method 2 provides finer control
over operation execution, enabling targeted evaluation of specific system
functionalities.

\subsection{Latency}

\subsubsection{Region vs Global SOI}
\label{subsec:impacto-latencia-local-vs-global}
To draw conclusions about the latency of operations with different \glspl{soi},
we used several devices, each performing 30 simultaneous operations. 
Of these operations, 60\% were designated as puts, while the remaining 40\% were subscriptions.Within the 60\% allocated to puts, 30\% were mappings of pre-existing objects under a different key.

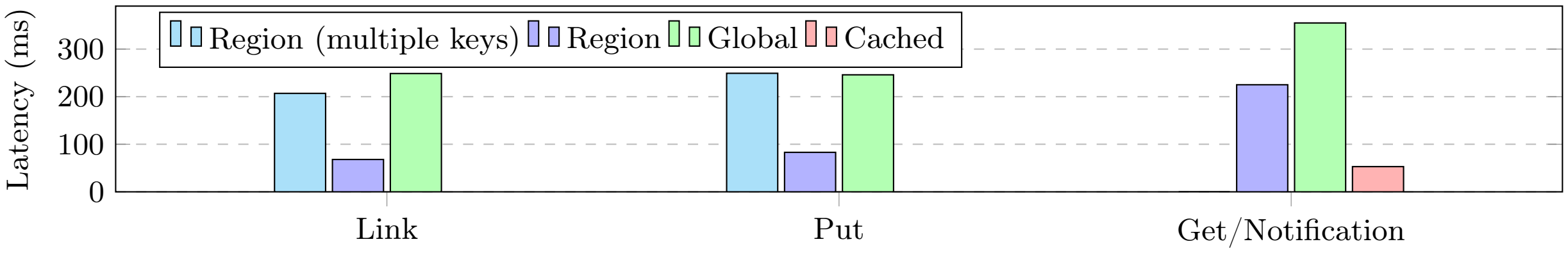
\begin{figure}
    \centering
    \footnotesize
    \begin{tikzpicture}
        \begin{axis}[
            ybar,
            xtick pos=left,
            height=3.5cm,
            ymin = 0,
            bar width=15pt,
            width=\linewidth,
            ylabel={Latency (ms)},
            legend style={legend columns=-1},
            legend pos=north west,
            ymajorgrids=true,
            grid style=dashed,
            xtick=data,
            xticklabel style   = {align=center},
            xticklabels={Link, Put, Get/Notification},
        %     symbolic x coords={A, B, C},
              enlarge x limits=0.3,
        ]

          \addplot [fill=cyan!30] coordinates {
            (1,206.94) 
            (2,249.16)
            (3, 0)
            };

        \addplot [fill=blue!30] coordinates {
            (1,68) 
            (2,83)
            (3,225.04)
            };
               
        \addplot [fill=green!30] coordinates {
            (1,248.67) 
            (2,245.95) 
            (3,354.93)
            };
     
            \addplot [fill=red!30] coordinates { 
            (3,53)
            };
            
        \legend{Region (multiple keys),  Region, Global, Cached}
        \end{axis}
    \end{tikzpicture}
    \vspace{-5pt}
     \caption{Latency of operations with Region and Global SOI.}
    \label{fig:gráfico-latencias}
\end{figure}

The latency between the start of an operation and the reception of its
acknowledgment is 3 to 4 times lower for \textsl{Region}-scoped
\texttt{put} and \texttt{link} operations than for their
\textsl{Global}-scoped counterparts (Figure~\ref{fig:gráfico-latencias}).
The difference becomes smaller when multiple keys are involved, due to the
additional processing steps required by \texttt{link} operations.
The time for a subscription is measured from the moment a \texttt{get} or \texttt{subscribe} operation is issued on a key until the first notification related to that key is received. As shown in the figure, the latency for notifications about data with a \textsl{Global} \gls{soi} (not cached in the region's edge server) is higher than the same operation for a local key. However, this latency is affected by the values of the \textit{subscription catalog send and reply times}.
In this first experiment, these periods were set to $10\,\mathrm{ms}$. 
Then, to evaluate the sensitivity of the system to these period parameters, 
we ran a follow-up experiment where we varied the value of both periods from $1$ to $1000\,\mathrm{ms}$. In each experiment, both periods were set to the same value.

\begin{figure}
\centering
\footnotesize
\begin{tikzpicture}
\begin{axis}[
    height=3.5cm,
    width=.95\linewidth,
    xlabel={Periods (ms) (log scale)},
    ylabel style={align=center}, 
    ylabel={Latency (ms)\\ (log$_2$ scale)},
    xmax=1000,
    xtick={1, 10,100,1000},
    xticklabels={${1}$, ${10}$, ${100}$, ${1000}$}, 
    legend pos=north west,
    ymajorgrids=true,
    grid style=dashed,
    xmode=log,
    ymode=log, log basis y={2},
    ytick={32,64,128,256,512,1024,2048},
    yticklabels={${32}$, ${64}$, ${128}$, ${256}$, ${512}$, ${1024}$, ${2\,048}$}, 
nodes near coords=,
]
    \addplot[
        color=blue,
        mark=*,
    ]
    coordinates {
     (1,197.9) (10,231.3) (100,368.8) (1000,2409.3)
    };
     \addlegendimage{black,fill=red!30,ybar, ybar legend}
    \addplot [
        ybar,
        fill=red!30
    ]
    coordinates { (0.1,53) };
    \legend{Non-Cached data, Cached data}

\end{axis}
\end{tikzpicture}
\caption{Latency for notifications about 
\textsf{Global} data, for values cached at the edge 
and values in the cloud (non-cached). }
\label{fig:delays}
\end{figure}
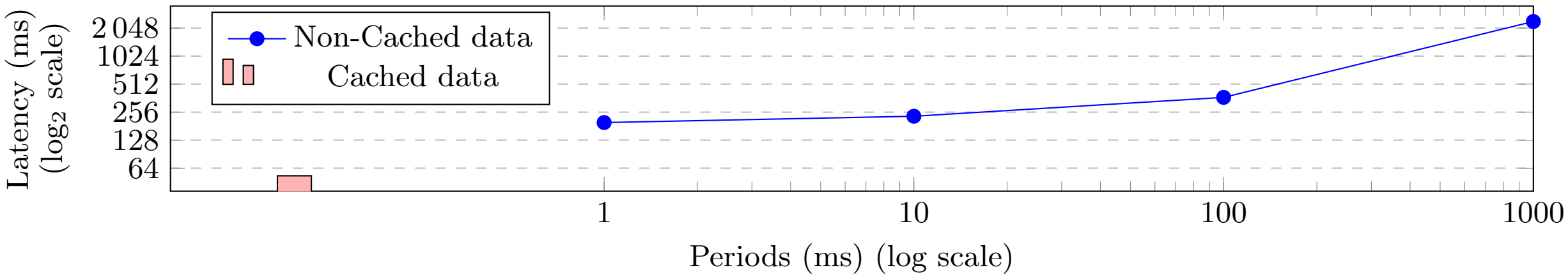

The results in Figure~\ref{fig:delays} show the average latency for each period (in blue) and contrast it with the latency for cached data (in red). As expected, the longer the period within the dissemination window, the higher the latency. Compared to the scenario where the object is cached, the latency is significantly higher; even for a $1\,\mathrm{ms}$ period, it increases from $53\,\mathrm{ms}$ (when cached) to $\approx 198\,\mathrm{ms}$.

\subsubsection{Download}

% Regarding \texttt{download} operations, when targeting objects with \textit{Global} \gls{soi}, 
% the size of the cache is a critical variable to consider. When the object is already cached, the latency value is significantly lower compared to the same operation in a local scenario. However, when the object is not cached, the latency from initiating the download until receiving the object increases significantly, surpassing the latency for local operations. Note, however, that the cache can also host data with \textit{Region} \gls{soi} (see section~\ref{sec:substrate}). So, the fast cache access is also valid for some of such data.

Regarding the latency of the download operation, we conducted experiments for several scenarios.
In the \textit{Region Device (RD)} scenario, the download is served directly from a device within the same region. In the \textit{Cached Edge (*CE)} scenario, regardless of the data's \gls{soi}, the operation is served from the cache of the region's edge server. For the \textit{Region(r) Cached Edge (RrCE)} scenario, the requested item is not available in the region, but is cached on the edge server where the item was originally published. In this case, the download request is routed from the local edge server to the one in the target region. The \textit{Region(r) Device (RrD)} scenario is similar to the RrCE scenario, but the item is not cached at the edge and therefore must be obtained from a device node in the same region.
Finally, for the \textit{Global} (G) scenario, we downloaded each file multiple times from the cloud at different times of the day and calculated the average latency.

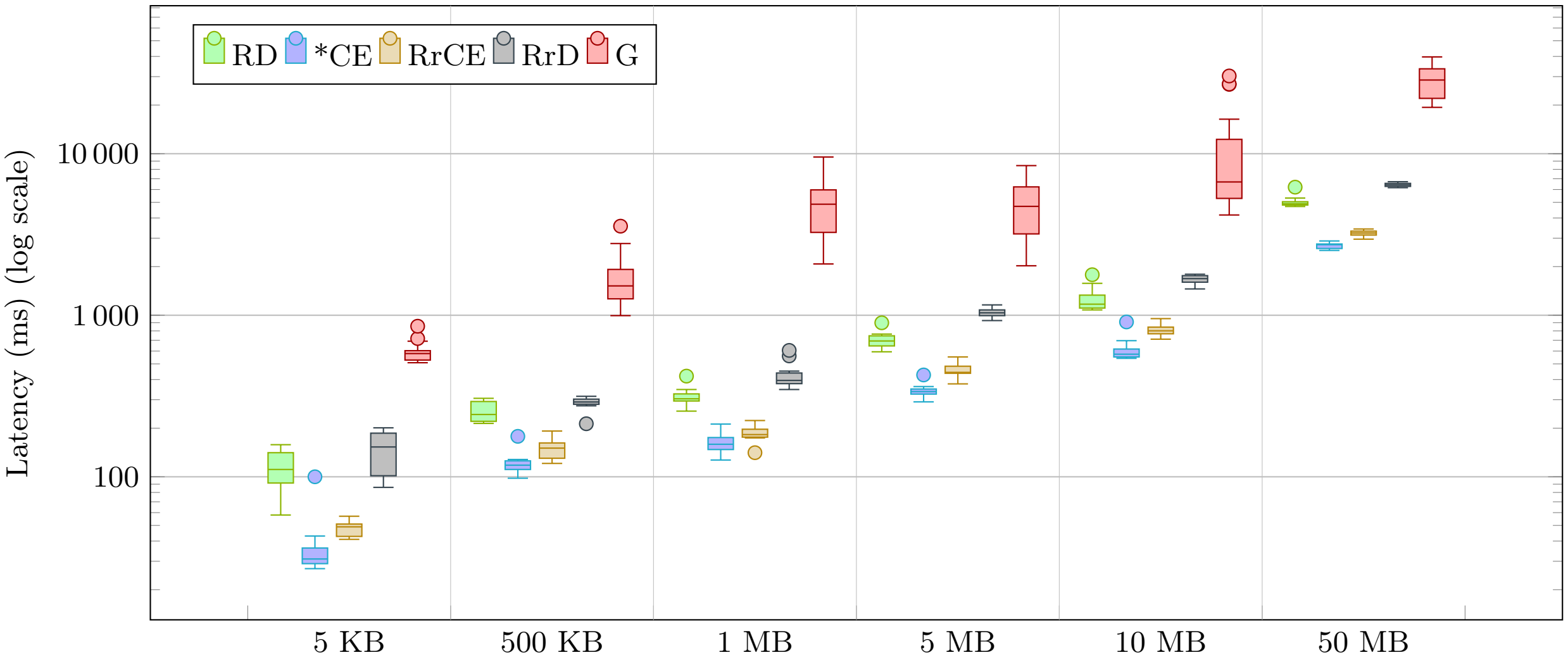
\begin{figure}[t]
%\centering
\footnotesize
\begin{tikzpicture}
\begin{axis}[
height=8cm,
  boxplot/draw direction=y,
  boxplot={
    draw position={floor(\plotnumofactualtype/5) + 0.1625 + (0.125 + 0.04375)*mod(\plotnumofactualtype,5)},
    box extend=0.125,
    % 0.1625 + (0.125+0.04375)(4 mod 5)
  },
  legend columns=5,
    legend pos=north west,
    xtick={0,1,2,...,10},
    x tick label as interval,
    ylabel style={align=center}, 
    xtick pos=left,
    xticklabels={%
        {5 KB},%
        {500 KB},%
        {1 MB},%
        {5 MB},%
        {10 MB},%
        {50 MB}%
    },
    x tick label style={
        text width=5cm,
        align=center
    },
    legend entries={
 	RD,
	*CE,
	RrCE,
	RrD,
	G
		},
  x=2.12cm,
ymode=log,
    yticklabels={${10}$, ${100}$, ${1\,000}$, ${10\,000}$},
  ymajorgrids,
  ylabel=Latency (ms) (log scale),
	]

\addlegendimage{applegreen,fill=green!30,ybar stacked}
\addlegendimage{ballblue,fill=blue!30,ybar stacked}
\addlegendimage{darkgold,fill=darkgold!30,ybar stacked}
\addlegendimage{charcoal,fill=gray!50,ybar stacked}
\addlegendimage{darkred,fill=red!30,ybar stacked}

\draw[gray!50,very thin]  ({axis cs:1,0}|-{rel axis cs:0,1}) -- ({axis cs:1,0}|-{rel axis cs:0,0});
\draw[gray!50,very thin] ({axis cs:2,0}|-{rel axis cs:0,1}) -- ({axis cs:2,0}|-{rel axis cs:0,0});
\draw[gray!50,very thin]  ({axis cs:3,0}|-{rel axis cs:0,1}) -- ({axis cs:3,0}|-{rel axis cs:0,0});
\draw[gray!50,very thin] ({axis cs:4,0}|-{rel axis cs:0,1}) -- ({axis cs:4,0}|-{rel axis cs:0,0});
\draw[gray!50,very thin] ({axis cs:5,0}|-{rel axis cs:0,1}) -- ({axis cs:5,0}|-{rel axis cs:0,0});

% 5KB
\addplot[color=applegreen,fill=green!30]
table[row sep=\\,y index=0] {
data\\
0.058\\
0.089\\
0.102\\
0.135\\
0.158\\
0.120\\
0.147\\
0.091\\
0.092\\
0.153\\
0.111\\
};
\addplot[color=ballblue,fill=blue!30]
table[row sep=\\,y index=0] {
data\\
0.1\\
0.029\\
0.029\\
0.032\\
0.034\\
0.027\\
0.043\\
0.03\\
0.037\\
0.028\\
};
\addplot[color=darkgold,fill=darkgold!30]
table[row sep=\\,y index=0] {
data\\
0.057\\
0.053\\
0.041\\
0.045\\
0.05\\
0.042\\
0.051\\
0.051\\
0.042\\
0.048\\
};
\addplot[color=charcoal,fill=gray!50]
table[row sep=\\,y index=0] {
data\\
0.09\\
0.166\\
0.178\\
0.189\\
0.086\\
0.14\\
0.093\\
0.127\\
0.201\\
0.194\\
};
\addplot[color=darkred,fill=red!30]
table[row sep=\\,y index=0] {
data\\
0.676264\\
0.855225\\
0.578474\\
0.584032\\
0.508296\\
0.525325\\
0.582308\\
0.514417\\
0.530478\\
0.588733\\
0.528158\\
0.556561\\
0.717557\\
0.580149\\
0.690775\\
0.647878\\
0.508598\\
0.530229\\
0.582520\\
0.527365\\
};

% 500KB
\addplot[color=applegreen,fill=green!30]
table[row sep=\\,y index=0] {
data\\
0.296\\
0.214\\
0.248\\
0.216\\
0.299\\
0.243\\
0.229\\
0.306\\
0.289\\
0.225\\
0.216\\
};
\addplot[color=ballblue,fill=blue!30]
table[row sep=\\,y index=0] {
data\\
0.178\\
0.124\\
0.098\\
0.113\\
0.111\\
0.123\\
0.126\\
0.111\\
0.128\\
0.107\\
};
\addplot[color=darkgold,fill=darkgold!30]
table[row sep=\\,y index=0] {
data\\
0.192\\
0.188\\
0.134\\
0.147\\
0.127\\
0.159\\
0.154\\
0.129\\
0.121\\
0.163\\
};
\addplot[color=charcoal,fill=gray!50]
table[row sep=\\,y index=0] {
data\\
0.299\\
0.306\\
0.282\\
0.281\\
0.281\\
0.275\\
0.303\\
0.315\\
0.213\\
0.301\\
};
\addplot[color=darkred,fill=red!30]
table[row sep=\\,y index=0] {
data\\
2.779684\\
1.851288\\
1.908566\\
1.194968\\
1.073458\\
0.994660\\
1.559437\\
1.962241\\
2.019765\\
1.649116\\
2.385616\\
3.560070\\
1.278405\\
1.135945\\
1.353411\\
1.479365\\
1.329978\\
1.573281\\
1.219144\\
1.326213\\
};

% 1MB
\addplot[color=applegreen,fill=green!30]
table[row sep=\\,y index=0] {
data\\
0.314\\
0.304\\
0.335\\
0.296\\
0.303\\
0.28\\
0.293\\
0.317\\
0.347\\
0.255\\
0.42\\
};
\addplot[color=ballblue,fill=blue!30]
table[row sep=\\,y index=0] {
data\\
0.212\\
0.182\\
0.142\\
0.179\\
0.127\\
0.147\\
0.155\\
0.163\\
0.163\\
0.149\\
};
\addplot[color=darkgold,fill=darkgold!30]
table[row sep=\\,y index=0] {
data\\
0.223\\
0.185\\
0.194\\
0.141\\
0.198\\
0.18\\
0.179\\
0.175\\
0.174\\
0.199\\
};
\addplot[color=charcoal,fill=gray!50]
table[row sep=\\,y index=0] {
data\\
0.606\\
0.451\\
0.392\\
0.347\\
0.398\\
0.403\\
0.376\\
0.381\\
0.56\\
0.374\\
};
\addplot[color=darkred,fill=red!30]
table[row sep=\\,y index=0] {
data\\
4.697900\\
3.129517\\
3.145012\\
5.181541\\
2.854535\\
2.077449\\
4.389725\\
5.162525\\
3.369581\\
4.867965\\
9.1117807\\
9.536270\\
4.857809\\
6.684280\\
5.639502\\
5.621930\\
9.293712\\
6.303692\\
2.385778\\
};

% 5MB
\addplot[color=applegreen,fill=green!30,boxplot={draw position=3.125}]
table[row sep=\\,y index=0] {
data\\
0.898\\
0.755\\
0.733\\
0.693\\
0.765\\
0.658\\
0.684\\
0.634\\
0.737\\
0.621\\
0.594\\
};
\addplot[color=ballblue,fill=blue!30]
table[row sep=\\,y index=0] {
data\\
0.427\\
0.348\\
0.325\\
0.325\\
0.332\\
0.311\\
0.362\\
0.35\\
0.291\\
0.342\\
};
\addplot[color=darkgold,fill=darkgold!30]
table[row sep=\\,y index=0] {
data\\
0.539\\
0.495\\
0.437\\
0.438\\
0.376\\
0.552\\
0.439\\
0.449\\
0.447\\
0.417\\
};
\addplot[color=charcoal,fill=gray!50]
table[row sep=\\,y index=0] {
data\\
1.092\\
1.052\\
0.987\\
1.018\\
1.036\\
1.034\\
0.956\\
1.159\\
0.927\\
1.088\\
};
\addplot[color=darkred,fill=red!30]
table[row sep=\\,y index=0] {
data\\
3.708293\\
2.844865\\
4.771067\\
3.623514\\
3.875197\\
8.291126\\
3.338444\\
3.038533\\
2.498487\\
2.564393\\
6.681752\\
8.440054\\
2.024067\\
4.720191\\
4.721499\\
5.299025\\
6.379463\\
8.129164\\
6.083927\\
};

% 10MB
\addplot[color=applegreen,fill=green!30]
table[row sep=\\,y index=0] {
data\\
1.32\\
1.344\\
1.211\\
1.09\\
1.09\\
1.079\\
1.126\\
1.171\\
1.151\\
1.782\\
1.576\\
};
\addplot[color=ballblue,fill=blue!30]
table[row sep=\\,y index=0] {
data\\
0.909\\
0.696\\
0.578\\
0.576\\
0.572\\
0.541\\
0.563\\
0.545\\
0.548\\
0.631\\
};
\addplot[color=darkgold,fill=darkgold!30]
table[row sep=\\,y index=0] {
data\\
0.953\\
0.877\\
0.847\\
0.837\\
0.798\\
0.711\\
0.795\\
0.759\\
0.733\\
0.804\\
};
\addplot[color=charcoal,fill=gray!50]
table[row sep=\\,y index=0] {
data\\
1.455\\
1.794\\
1.645\\
1.771\\
1.775\\
1.576\\
1.721\\
1.693\\
1.678\\
1.588\\
};
\addplot[color=darkred,fill=red!30]
table[row sep=\\,y index=0] {
data\\
8.116530\\
5.746512\\
13.722673
18.069346\\
5.503367\\
4.921618\\
4.174809\\
10.811303\\
30.283569\\
5.260821\\
16.354915\\
6.686015\\
5.315080\\
5.139135\\
26.972801\\
5.745656\\
7.621124\\
4.258437\\
8.389503\\
26.884002\\
};

% 50MB
\addplot[color=applegreen,fill=green!30]
table[row sep=\\,y index=0] {
data\\
4.786\\
4.872\\
4.712\\
6.208\\
4.836\\
4.904\\
4.974\\
4.999\\
5.316\\
5.086\\
4.738\\
};
\addplot[color=ballblue,fill=blue!30]
table[row sep=\\,y index=0] {
data\\
2.727\\
2.657\\
2.567\\
2.754\\
2.883\\
2.763\\
2.521\\
2.519\\
2.763\\
2.742\\
};
\addplot[color=darkgold,fill=darkgold!30]
table[row sep=\\,y index=0] {
data\\
3.237\\
3.333\\
2.958\\
3.219\\
3.42\\
3.158\\
3.271\\
3.386\\
3.103\\
3.128\\
};
\addplot[color=charcoal,fill=gray!50]
table[row sep=\\,y index=0] {
data\\
6.709\\
6.451\\
6.355\\
6.56\\
6.669\\
6.36\\
6.532\\
6.246\\
6.161\\
6.249\\
};
\addplot[color=darkred,fill=red!30]
table[row sep=\\,y index=0] {
data\\
20.567112\\
33.533725\\
22.271841\\
23.445452\\
34.357673\\
20.669522\\
20.322416\\
19.362939\\
29.294753\\
29.908441\\
33.533725\\
36.078484\\
39.743455\\
28.014676\\
29.150779\\
33.300795\\
26.625043\\
34.222704\\
21.200854\\
27.896695\\
};

\end{axis}
\end{tikzpicture}
\caption{Download operation latency.} % for multiple files from \sysfull and Cloud.}
\label{fig:cloud_comparison_graph}
\end{figure}
The results presented in Figure~\ref{fig:cloud_comparison_graph}, show that the best performance is consistently achieved when the data is cached within the region. In addition, retrieving an object from a neighboring region (with \textsl{Region(r)} \gls{soi}) often proves to be faster than retrieving it from a device within the current region. In all experiments, these values were consistently lower than the latency experienced when retrieving content with \textsl{Global} \gls{soi} from the cloud.

\subsubsection{Priority versus Non-Priority Subscriptions}

To measure the impact of priority subscriptions versus non-priority subscriptions on notification latency, we used two edge servers, each responsible for a specific region. We ran traces similar to the previous experiment, but this time with devices in one region (A) performing high-priority subscriptions to objects published by devices in the other region (B).

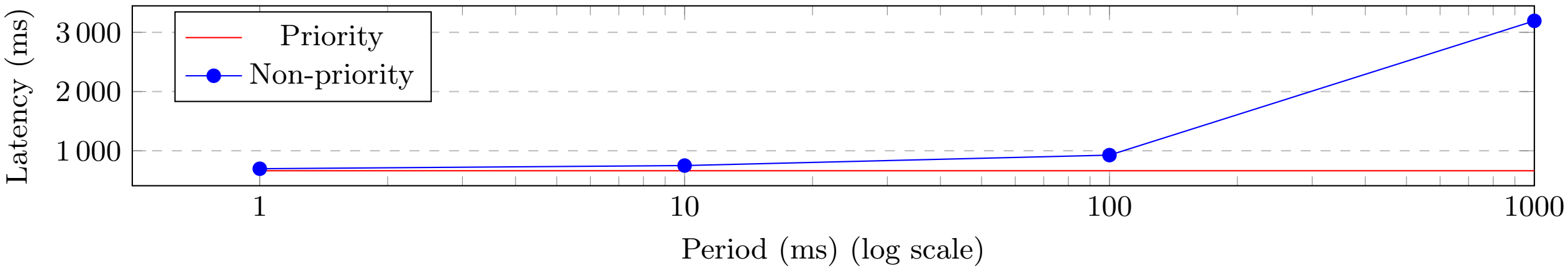
\begin{figure}
\centering
\footnotesize
\begin{tikzpicture}
\begin{axis}[
    height=3.5cm,
    width=1\linewidth,
    xlabel={Period (ms) (log scale)},
    ylabel={Latency (ms)},
    xmax=1000,
    xtick={1, 10,100,1000},
    xticklabels={${1}$, ${10}$, ${100}$, ${1000}$}, 
        yticklabels={0,0,${1\,000}$,${2\,000}$, ${3\,000}$},
    legend pos=north west,
    ymajorgrids=true,
    grid style=dashed,
    xmode=log,
    ]    
    \addplot[
        color=red,
    ]
    coordinates {
     (1,662.6)  (1000, 662.6) };
     
    \addplot[
        color=blue,
        mark=*,
    ]
    coordinates {
     (1,696.4) (10,750) (100, 926.2) (1000, 3193.8) };

       \legend{Priority,  Non-priority}
  \end{axis}
\end{tikzpicture}  
\caption{Latency from the moment a \texttt{put} is made in a region until the notification is received in another region,  varying the subscription catalog send and reply periods.}
\label{fig:prio}
\end{figure}

With the subscriptions installed (in the cloud), 
Figure~\ref{fig:prio} shows the time from when a publication is made in region B to when the notification reaches devices in region A.
This process includes several steps: sending the object from the device to the edge server, forwarding the object from the edge server to the cloud, storing the object and matching it against subscriptions in the cloud, waiting for the next subscription catalog response window, receiving the notifications at the edge server, and delivering the notifications to the devices.

As expected, when the \emph{subscription catalog send and reply periods} are set to $1\,\mathrm{ms}$, the impact of using high-priority subscriptions is negligible because the notification latency is virtually the same: $662.6$ versus $696.4\,\mathrm{ms}$.
However, this impact is directly proportional to periods, so as the latter increase, so does the impact. For periods of 1 second (which is normal), a regular notification will take about 3 seconds, while a high-priority notification will still take $662.6\,\mathrm{ms}$.

\subsection{Energy}

To evaluate the impact of \textsl{Region} \gls{soi} operations.
on 
battery usage, 
we ran experiments focusing exclusively on \textsl{Global} operations and then exclusively on \textsl{Region} operations. Each experiment consisted of a mix of puts and subscriptions issued with a period of $\approx 5$ seconds.
The operation distribution was 60\%  puts and 40\%  
subscriptions.
For the former, we also defined that 50\% of the put operations are in fact remaps. 

To measure battery usage, 
we used the \emph{Batterystats} tool on real devices. This tool is built into the Android framework and collects battery related data directly from the device. 

In the \textsl{Global} setting, the experiment lasted approximately 45 minutes. On average, the devices consumed 3\% of their battery, resulting in an average consumption rate of 4.08\% per hour.
In the \textsl{Region} setting, the consumption was higher, with the same amount of energy consumed in $\approx 16$ minutes, resulting in an average consumption rate of 11.14\% per hour.
This difference is due to the additional messages shared by the devices to manage data locally in the region. Therefore, we can conclude that devices performing operations in regional contexts can be expected to consume more battery due to the additional management required to maintain the proper functioning of the system. In the context of data with \textsl{Global} \gls{soi}, the responsibility for this management is delegated to the cloud, shifting the energy burden from the devices to the cloud.

\subsection{Device Memory Consumption}

Considering that mobile devices have the burden of storing the data and the metadata of all data with \textsl{Region} or \textsl{Region(r)} \gls{soi}, we conducted an analysis 
of the amount of system maintenance data stored by devices.
Each \texttt{put} operation generates a metadata object of the form 
$40\,\mathrm{bytes}$ plus the item's description (which is application-dependent) and a list of replicas (download locations). 
In turn, each {subscription} requires $16\,\mathrm{bytes}$
plus the list of filter operations (also application dependent).
%

%Using the same parameters as in Subsection~\ref{subsec:impacto-latencia-local-vs-global}, we observed that, on average, a device stored an additional $25\,\mathrm{bytes}$ of metadata per object, in addition to the data it published and downloaded. This metadata corresponds to objects placed in the \gls{kv} store under keys managed by the group to which the device belongs to.

%%%%%%%%%%%%%%%%%%%%%%%%%%%%%%%%%%%%%%%%%%%%%%%%%%%%%%%%%%%%%%%%%%%%%%%%%%%%%%%%%%%%%%%%%%%%%%%%%%%%%%%%%%%%%%%%%%%%%%%%%%%%%%%%%%%%%%%%%%%%%%%%%%%%%%%%%%%%%%%%%%%%%%%%%%%%%%%%%%

  \section{Related Work}
% \todo[inline]{atualizar

% ElfStore~\cite{DBLP:conf/icws/MongaRS19} is a data storage system tailored for edge and fog computing scenarios. It provides a federated storage solution for streams of data blocks, leveraging reliable fog devices as a super-peer network to oversee edge resources. This architecture uses federated metadata indexing with Bloom filters, allowing data to be located within two hops and keeping approximate global statistics on the reliability and storage capacity of edge devices. The data blocks are stored on edge devices, and a differential replication scheme is employed to ensure both minimum reliability and balanced storage utilization.
% }
%IoTEF: A Federated Edge-Cloud Architecture for Fault-Tolerant IoT Applications
%
%EDGESTORE: A single namespace and resource-aware federation file system for edge servers
%A Federated Edge Cloud-IoT Architecture
%
%A Storage Resource Collaboration Model Among Edge Nodes in Edge Federation Service

This section reviews related work that shares similar goals with \sys. The focus was on general-purpose storage systems, such as EdgeKV~(\cite{EdgeKV20-2}), Griffin~(\cite{Griffin20}), RedWedding~(\cite{RedWedding18}), SessionStore~(\cite{SessionStore20}), WorkersKV\footnote{\url{https://blog.cloudflare.com/workers-kv-is-ga/}}, ElfStore~(\cite{DBLP:conf/icws/MongaRS19}), and DataFog~(\cite{DataFog18}).
We also considered Fog05\footnote{\url{https://fog05.io/}}, which aims to provide a decentralized IaaS cloud-like platform with basic PaaS services, and CloudPath~(\cite{CloudPath17}), an execution environment that enables developers to run applications in a hierarchy of data centers using a subscription system.
Additionally, we examined application-specific works, such as FBase~(\cite{FBase20}), a data replication service for distributed applications, the work in \cite{DistKV19}, a distributed storage platform for  messaging services between mobile devices, and VisionEdge~(\cite{VisionEdge18}), designed for real-time storage and processing of data from multiple cameras at the edge.

\paragraph{Support Nodes}
Nagato et al.'s distributed messaging service uses only small edge servers for data storage and communication. DataFog and RedWedding leverage both edge nodes for low latency and cloud services for fault tolerance, with edge replicas communicating among themselves for data transfer.
Griffin decides data storage locations at the root of the hierarchy (cloud), with client read/write operations at the edge nodes. CloudPath and SessionStore extend the cloud architecture through a hierarchy of data centers, acting as partial and temporary replicas.
VisionEdge uses end-nodes like surveillance cameras with processing mechanisms to process real-time video frames, communicating with edge nodes via WiFi or mobile networks, and cloud for backups.

With its local and global storage, \sys presents a novel approach that leverages the resources of devices, edge servers and cloud.
The data placement is controllable by the applications themselves.

\paragraph{Data Model}
EdgeKV, Griffin, WorkersKV
data is organized into \gls{kv} pairs where unique keys are associated with values.
RedWedding offers an extended version of this model
that supports complex data structures such as Lists, Sets, and Bitmaps.
CloudPath, SessionStore, FogStore, DataFog use Wide-Column Store where  data is organized into tables with rows consisting of a key and values corresponding to other columns, effectively making it a two-dimensional key-value store.
Dqlite applies the classical relational data model.
FogStore and DataFog structure data with spatiotemporal information, storing unique identifiers, values, timestamps, and the data's latitude and longitude. 
\sys extends the base \gls{kv} model by enabling seamless indexing with multiple keys.

\paragraph{Persistence}
 CloudPath stores data persistently in the cloud, with lower levels acting as caches. Nagato et al.'s service keeps user data values on home servers, with cached references on other nodes.
DataFog, VisionEdge, SessionStore, and FBase use edge nodes as partial caches or buffers, periodically syncing data to the cloud for persistence and fault tolerance.
\sys differentiates itself by allowing applications to control the level of durability. 

\paragraph{Data Partitioning}
Griffin uses a monitoring system to gather and report on system resources, making informed decisions about data distribution. Similarly to \sys, FBase allows applications to control data partitioning using \textit{keygroups}, grouping logically related data for natural partitioning.
Other systems distribute data based on location and write activity, migrating data to relevant areas. \sys also does this explicitly with the \gls{soi} concept.

\paragraph{Data Replication}
FogStore considers data origin, failure groups, and replication factor, placing replicas in the nearest node and additional replicas in non-failure group nodes. EdgeVK uses a leader-based replication system with the Raft consensus algorithm for data consistency.
Nagato et al.'s framework allows cache updates after changes to the original replica, with user-defined caching rules. CloudPath replicates data from higher nodes when queried and periodically updates higher levels for writes.
FBase ensures that the data is replicated to the cloud after a limited storage period at the edge.
In \sys, replication is a medium to guarantee the specified  durability and \gls{soi} properties, as will be detailed in Section~\ref{sec:substrate}.

% \textbf{Location Awareness}
% Systems like FogStore and DataFog offer mechanisms to locate the nearest replica to users, enabling quicker interactions. These systems also predict or identify user movement to relocate data to the destination replicas efficiently.
 \section{Conclusion}
%%%%%%%%%%%%%%%%%%%%%%%%%%%%%%%%%%%%%%%%%%%%%%%%%%%%%%
%%%%%%%%%%%%%%%%%%%%%%%%%%%%%%%%%%%%%%%%%%%%%%%%%%%%%%

This paper presented \sys, a key-value store for federations of hyper-local edge networks that integrates storage across devices, edge servers, and cloud infrastructure. By combining durability and Scope of Interest (\gls{soi}) abstractions, \sys allows applications to explicitly control where data is stored and disseminated, balancing latency, availability, resource usage, and privacy requirements.

Our evaluation highlights the tradeoffs between regional and global data management. Data confined to a region benefits from lower latency, improved privacy, and continued operation during Internet outages, at the cost of increased storage and replication responsibilities on participating devices. In contrast, globally scoped data reduces the burden on edge resources and provides universal accessibility, but may incur higher latency and broader data exposure. Edge caching mitigates much of this overhead, enabling access latencies close to those achieved in regional deployments.

Overall, the results demonstrate that \sys effectively leverages the storage resources available across the device-edge-cloud continuum while giving applications explicit control over data visibility and durability, a capability that is increasingly important for emerging AI, collaborative, and IoT applications.

% \section*{Acknowledgments}
% This work was supported by UID/04516/NOVA Laboratory for Computer Science and Informatics (NOVA LINCS) with the financial support of FCT.IP

\bibliographystyle{plain} 
\bibliography{refs}

\end{document}